\pdfoutput=1
\documentclass[aps,prl,twocolumn,superscriptaddress]{revtex4-2}
\usepackage[table,dvipsnames]{xcolor} 
\usepackage[colorlinks=true,
			hyperindex,
		    linkcolor = NavyBlue,
		    anchorcolor = NavyBlue,
		    citecolor = Green,
		    filecolor = NavyBlue,
		    urlcolor = NavyBlue,
			breaklinks=true]{hyperref} 
\usepackage[pass]{geometry} 
\usepackage{graphicx} 
\usepackage[utf8]{inputenc} 
\usepackage[T1]{fontenc} 
\usepackage{lmodern} 
\DeclareGraphicsExtensions{.png,.jpg,.eps,.pdf}
\usepackage{amsmath} 
\usepackage[capitalise]{cleveref} 
\crefname{section}{Sec.}{Secs.} 
\usepackage{etoolbox} 
\usepackage{comment} 
\usepackage{bm} 
\usepackage{amssymb} 
\usepackage{mathtools} 
\usepackage[normalem]{ulem} 
\usepackage[nohyperlinks]{acronym} 

\DeclareMathOperator{\Tr}{Tr} 

\newcommand{\RR}{\mathbb{R}}
\newcommand{\NN}{\mathbb{N}}
\newcommand{\PP}{\mathbb{P}} 

\renewcommand{\vec}[1]{\bm{#1}} 

\DeclarePairedDelimiterX{\abs}[1]{\lvert}{\rvert}{%
  \ifblank{#1}{\,\cdot\,}{#1}
}   

\DeclarePairedDelimiterX\norm[1]\lVert\rVert{%
  \ifblank{#1}{\,\cdot\,}{#1}
}   

\newcommand{\lpnorm}[2][p]{\norm{#2}_{\ell_{#1}}}   

\providecommand\given{}
\newcommand\SetSymbol[1][]{%
  \nonscript\:#1\vert
  \allowbreak
  \nonscript\:
  \mathopen{}}
\DeclarePairedDelimiterX\Set[1]\{\}{%
  \renewcommand\given{\SetSymbol[\delimsize]}
  #1
}

\DeclarePairedDelimiterX\innerp[2]{\langle}{\rangle}{%
  \ifblank{#1}{\,\cdot\,}{#1} , \ifblank{#2}{\,\cdot\,}{#2}%
}

\DeclarePairedDelimiterX\sandwich[3]{\langle}{\rangle}%
  {#1\,\delimsize\vert\kern0.15ex\mathopen{}#2\kern0.15ex\delimsize\vert\kern0.15ex\mathopen{}#3}

\DeclareMathOperator*{\argmin}{arg\,min} 
\DeclareMathOperator{\supp}{supp} 
\DeclareMathOperator{\cov}{Cov} 
\DeclareMathOperator{\var}{Var} 
\DeclarePairedDelimiter{\expval}{\langle}{\rangle} 
\newcommand{\exact}{\mathrm{exact}} 

 \definecolor{martin}{rgb}{0,.4,1}

\definecolor{opus}{rgb}{.6,0,.6}

\definecolor{bruno}{RGB}{0,200,200}

\definecolor{abbas}{rgb}{0,0.5,0}

\makeatletter
\newcommand{\SGAppendixContents}{%
    \section*{Contents}%
    \begingroup
        \setcounter{tocdepth}{2}%
        \def\l@section{\@dottedtocline{1}{0em}{2.5em}}%
        \def\l@subsection{\@dottedtocline{2}{2.5em}{1.9em}}%
        \@input{\jobname.apptoc}%
    \endgroup
    \if@filesw
        \expandafter\newwrite\csname tf@apptoc\endcsname
        \immediate\openout\csname tf@apptoc\endcsname=\jobname.apptoc\relax
    \fi
}
\newcommand{\SGAppendixSection}[2]{%
    \section{#1}\label{#2}%
    \addcontentsline{apptoc}{section}{\protect\numberline{\thesection}#1}%
}
\newcommand{\SGAppendixSubsection}[2]{%
    \subsection{#1}\label{#2}%
    \addcontentsline{apptoc}{subsection}{\protect\numberline{\thesubsection}#1}%
}
\makeatother

\begin{document}

\title{Fast and shot-efficient Pauli-basis measurement design \\ for Hamiltonian expectation values}

\newcommand{\tuhh}{Hamburg University of Technology, Institute for Quantum-Inspired and Quantum Optimization, 21079 Hamburg, Germany} 
\newcommand{\eleQtron}{eleQtron GmbH, Heeserstr.\ 5, 57072 Siegen, Germany}

\author{Bruno Murta}
\email{bruno.murta@tuhh.de}
\affiliation{\tuhh}

\author{Abbas Ebadi}
\affiliation{\tuhh}

\author{Alexander Gresch}
\affiliation{\eleQtron} 
\affiliation{\tuhh}

\author{Martin Kliesch}
\email{martin.kliesch@tuhh.de}
\affiliation{\tuhh}


\begin{abstract}
When estimating expectation values on quantum computers, one often trades shorter circuits for more samples.
This is particularly relevant for sparse observables measured in local Pauli bases, as is common on noisy intermediate-scale quantum devices.
For this task, ShadowGrouping [Nat.\ Commun.\ 16, 689 (2025)] is the most sample-efficient protocol with single-qubit bases for standard molecular benchmarks. 
We trace its performance back to two effects.
Its adaptively generated measurement groups yield lower shot noise than static groupings, and its greedy shot allocation matches a global optimization over these groups at large shot budgets.
We then reduce its classical preprocessing time by more than an order of magnitude at comparable precision, from hours to minutes for the largest standard benchmark.
This enables benchmarks for molecular Hamiltonians with up to 30 qubits.
Extrapolating them, we predict that about $10^9$ samples suffice to reach chemical precision for 40-qubit molecular Hamiltonians in a minimal (STO-3G) basis.
At the repetition rates of superconducting qubits, such a quantum computation would take about a day. 
\end{abstract}

\maketitle
\hypersetup{
	pdftitle = {Fast and shot-efficient Pauli-basis measurement design for Hamiltonian expectation values},
	pdfauthor = {Bruno Murta; Abbas Ebadi; Alexander Gresch; Martin Kliesch},
	pdfsubject = {Quantum Physics (quant-ph)},
	pdfkeywords = {ShadowGrouping; Pauli-basis measurements; measurement grouping; shot allocation; energy estimation; classical shadows; variational quantum algorithms; quantum chemistry}
}
\acrodef{NISQ}{noisy intermediate-scale quantum}
\acrodef{RMSE}{root-mean-squared error}
\acrodef{QWC}{qubit-wise commutativity}
\acrodef{FC}{full commutativity}
\acrodef{SG}{ShadowGrouping}
\acrodef{DeRP}{Derandomized Shadows}
\acrodef{SI}{Sorted Insertion}
\acrodef{OGM}{Overlapped Grouping Measurements}
\acrodef{LDF}{Largest-Degree-First}
\acrodef{RP}{Randomized Paulis}
\acrodef{AP}{Adaptive Paulis}
\acused{SG}\acused{DeRP}\acused{SI}\acused{OGM}\acused{LDF}\acused{RP}\acused{AP}\acused{QWC}\acused{FC}

Identifying near-term quantum advantage in condensed matter physics and quantum chemistry~\cite{Cao19,McArdle20,Yoshioka24} must account for the constraints of \ac{NISQ} processors~\cite{Preskill18}. 
Because deep circuits for algorithms like quantum phase estimation~\cite{Kitaev95, MikeIke10} remain unfeasible, practical approaches rely on hybrid quantum-classical frameworks~\cite{BhartiCerveraLierta22NISQReview} 
such as the variational quantum eigensolver~\cite{Peruzzo14,Tilly22}, quantum subspace expansion~\cite{Motta24QSEreview}, and double-bracket quantum signal processing~\cite{Suzuki25DBQSP}. 
These methods generally rely on estimating the expectation values of prepared states (e.g., energy, gradients, and variance). As quantum hardware matures, these \ac{NISQ}-era developments can also provide warm starts~\cite{Tubman18orthogonalitycatastrophe} for fault-tolerant methods~\cite{ZhangYuan25FTQAsReview}.

Direct estimation is typically performed in the Pauli basis~\cite{McClean16,Kandala17}. 
Physical observables comprise a polynomial number of Pauli strings in the system size, each being sampled in the computational basis via single-qubit rotations~\cite{McArdle20,BhartiCerveraLierta22NISQReview}. 
Designing a measurement scheme thus requires determining which Pauli strings to sample per shot to minimize statistical noise.

Most protocols for generating measurement schemes tailored to observables of interest proceed in two steps: grouping jointly measurable Pauli strings, and allocating the shot budget across this pool of groups to minimize statistical error. 
Such static protocols differ in whether they partition strings into disjoint~\cite{Jena19,Verteletskyi20,Yen20,Gokhale20,Crawford21} or overlapping~\cite{overlappedgrouping2023,Yen23,Choi22,AEQuO:2023,Li25ROGS,Rowland26,Zhang2023} groups, and whether they prioritize observable coefficients~\cite{Crawford21,overlappedgrouping2023,Yen23,Choi22,Rowland26,Zhang2023} or rely solely on commutativity~\cite{Jena19,Yen20,Verteletskyi20,Gokhale20,AEQuO:2023,Li25ROGS}. 

Recently, two of us have introduced ShadowGrouping~\cite{Gresch2025}, a protocol that circumvents this conventional two-step approach by iteratively generating a group of jointly measurable Pauli strings and allocating a single shot to it, repeating this until the budget is exhausted. 
Other protocols~\cite{HuangKuengPreskill21} based on derandomizing local-Clifford classical shadows~\cite{Huang20} also follow this iterative approach. 
This group generation is adaptive, relying on a greedy selection from a dynamically updated ranking. 
Despite its simplicity, ShadowGrouping requires the smallest shot budget to achieve chemical precision with single-qubit bases for a standard benchmark set~\cite{Gresch2025,Kvantify26}.

In this work, we trace the origin of this efficiency and substantially improve its scalability. 
We demonstrate that the iterative approach constructs a pool of groups yielding lower shot noise than static heuristics under equivalent global optimizations, while reaching an allocation that is empirically indistinguishable from the optimal one over the generated pool in the large-shot regime.
Furthermore, we devise a more scalable variant of the protocol: the iterative shot-by-shot allocation is pursued only until the distribution of shots across groups stabilizes, after which this steady-state distribution is applied to the remainder of the shot budget.

\begin{figure*}[t]
    \centering
    \includegraphics[width=0.396\textwidth]{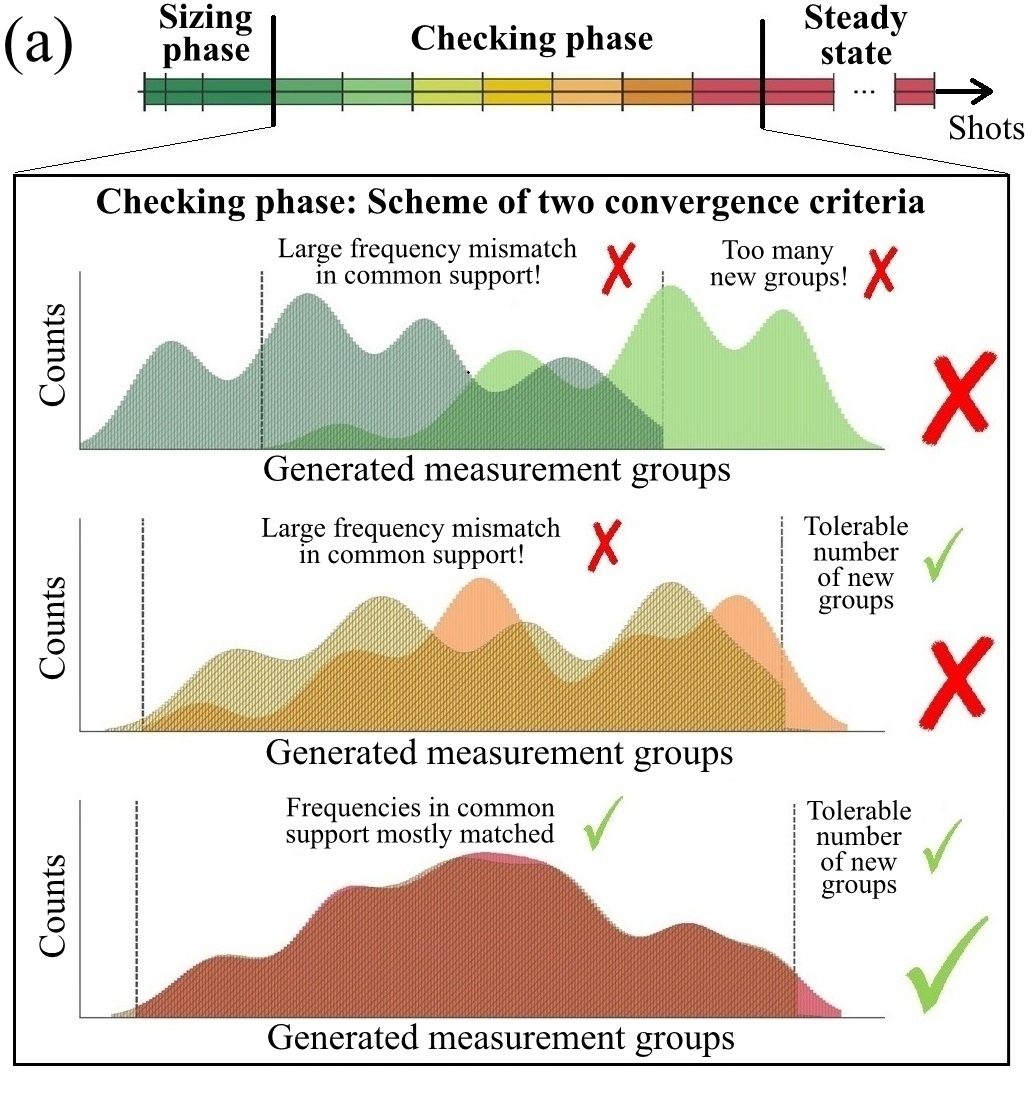}%
    \hfill
    \includegraphics[width=0.28\textwidth]{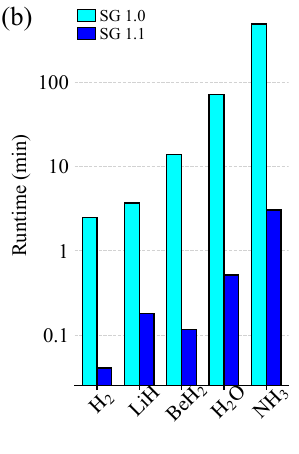}%
    \hfill
    \includegraphics[width=0.32\textwidth]{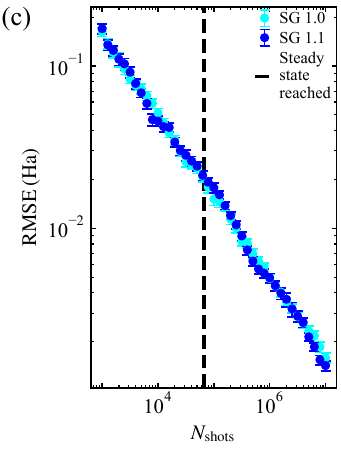}
    \caption{Schematic description of steady-state group generation of ShadowGrouping 1.1. 
    (a) The different phases of group generation. 
    (b) Preprocessing runtimes to generate a measurement scheme to attain chemical precision ($1.6$ mHa), showing enhanced scalability of version 1.1 over baseline 1.0. 
    (c) \Acf{RMSE} vs.~shot budget for the $\mathrm{NH}_3$ molecule. 
    Dashed line marks steady-state onset for version 1.1, showing precision remains indistinguishable from shot-by-shot generation.}
    \label{fig:steady_state}
\end{figure*}

\textit{ShadowGrouping protocol.---}We consider the direct estimation of observables in the Pauli basis. 
The inputs are the total shot budget $B \in \NN$ and the Pauli decomposition
\begin{equation}
	H = \sum_{i=1}^M h_i P_i.
\end{equation}
While we focus on the Hamiltonian due to the significance of energy estimation, this framework applies to any observable with a sparse Pauli representation. 
The output is a measurement scheme comprising a set of groups $\Set{Q_g}_{g=1}^G$ of jointly measurable Pauli strings in single-qubit bases (i.e., they are qubit-wise commuting), and the shot allocation $\Set{N^{(g)}_{\mathrm{shots}}}_{g=1}^G$ for each group, such that $\sum_{g=1}^G N^{(g)}_{\mathrm{shots}} = B$. 
The goal is to minimize the error in the estimation of $\Tr(\rho H)$ within shot budget $B$ for some state $\rho$ prepared on quantum hardware. 
This is a purely preprocessing step~\footnote{In other words, the whole set of measurement bases is determined before any measurements are performed on quantum hardware.} without access to state-dependent information like covariances~\footnote{This is based on the standard assumption that the state initialized on the quantum computer does not have an efficient classical representation.}.

ShadowGrouping minimizes the statistical error by targeting the Bernstein-inequality-based~\cite{Bernstein24} tail bound for an accuracy target $\epsilon$ of empirical energy estimators \cite{Gresch2025}
\begin{equation}\label{eq:Bernstein_bound}
	\PP\Big[\abs{\hat{E} - E} \geq \epsilon\Big] \leq 1.3 \exp \left( -\frac{\epsilon^2}{32 \lpnorm[1]{\vec{h}'}^2} \right), 
\end{equation} 
where the deviation of the empirical estimate $\hat{E}$ from the true energy $E$ is exponentially suppressed by the $\ell_1$-norm of the vector $\vec{h}'$ with the components
\begin{equation}
	h_i' \coloneqq \frac{\abs{h_i}}{\sqrt{N_i}}, \label{eq:h_prime}
\end{equation}
where $N_i = \sum_{g: P_i \in Q_g} N^{(g)}_{\mathrm{shots}}$ is the total number of samples collected for the Pauli string $P_i$. 
Thus, minimizing $\lpnorm[1]{\vec{h}'}$ improves the precision of the energy estimate.

ShadowGrouping~\cite{Gresch2025}, henceforth referred to as \emph{ShadowGrouping 1.0} (SG 1.0), constructs measurement groups iteratively. 
For each shot, the Pauli strings are ranked in descending order according to the weights~\footnote{Unmeasured strings ($N_i = 0$) take strict priority over measured ones, with ties broken by $\abs{h_i}$.}:
\begin{equation}
	w_i = \frac{\abs{h_i}}{\sqrt{N_i}} - \frac{\abs{h_i}}{\sqrt{N_i + 1}}. \label{eq:weight_function}
\end{equation}
The algorithm traverses this ranking sequentially, adding a Pauli string to the current group if it satisfies qubit-wise commutativity with all previously included strings. 
Once the group is maximal (i.e., no further string from the ranking can be added without breaking qubit-wise commutativity), a single shot is allocated to it, updating $N_i \leftarrow N_i + 1$ for the selected strings. 
This alters the string weights $w_i$, so that the ranking changes for the next shot.
This iterative generation continues until the shot budget $B$ is exhausted.

\textit{Steady-state group generation.---}The sequential construction in ShadowGrouping 1.0 makes it an adaptive procedure, but explicit shot-by-shot group generation is computationally costly for large shot budgets. 
However, after sufficiently many shots, the algorithm predominantly recycles a restricted collection of groups. 
This asymptotic behavior reflects the finite structural information of the Pauli decomposition and the equilibration of the shot distribution across strings (i.e., the weights $w_i \propto \abs{h_i}/N_i^{3/2}$ converge to a common baseline).
It is therefore reasonable to conjecture that explicit iterative generation can eventually be halted without degrading shot noise reduction. Such an approach requires finding a suitable halting condition.

\begin{figure*}[t]
    \centering
    \includegraphics[width=0.49\textwidth]{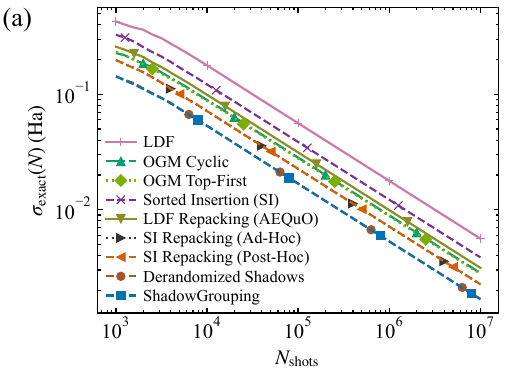}%
    \hfill
    \includegraphics[width=0.49\textwidth]{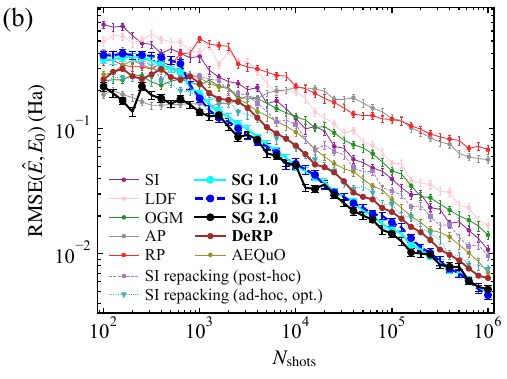}
    \caption{(a) Quality of measurement-group pools under optimized allocation. 
    Exact \ac{RMSE}~\eqref{eq:stdev_exact} vs.\ shot budget for the $\mathrm{NH}_3$ molecule. 
    Under identical shot allocation, the adaptive pools of ShadowGrouping (SG~1.1) and  \acf{DeRP}~\cite{HuangKuengPreskill21} yield the steepest error reduction. 
    (b) Iterative vs.\ global optimization. 
    Empirical \ac{RMSE} of the estimate $\hat{E}$ of the $\mathrm{NH}_3$ ground-state energy $E_0$ vs.\ shot budget. All \acs{SG} variants achieve identical leading noise reduction at large budgets.}
    \label{fig:pool_and_optimization}
\end{figure*}

Our new version 1.1 of ShadowGrouping (SG 1.1) exploits this behavior by monitoring the empirical distribution of generated groups across consecutive time bins, or \emph{windows} [\cref{fig:steady_state}(a)]. 
Each window is represented by a histogram that counts the numbers of shots in which each group was generated within that window. 
The shot-by-shot group generation halts once this histogram satisfies two convergence criteria (detailed in Appendix~\ref{sec:steady_state_group_generation}): 
(1) the probability mass of newly discovered groups is sufficiently small, and 
(2) the relative frequencies of shared groups between consecutive windows have stabilized. 
The steady-state group generation spans three phases. 
First, an initial coverage window ensures all Pauli strings are sampled at least once. 
Second, a \emph{sizing phase} iteratively doubles the window width until finite-sampling fluctuations become small enough to reliably check the convergence criteria.
Third, a \emph{checking phase} evaluates the two convergence criteria at this fixed window width. 
Once both criteria are met, the count histogram from the current window is repeated to fill the remainder of the shot budget.

\Cref{fig:steady_state}(b) shows the runtimes required to generate measurement schemes to attain chemical precision ($1.6$ mHa) for the ground state energies of five standard benchmark molecules (see Appendix~\ref{subsec:hamiltonian_benchmark_sets} for Hamiltonian specifications). While ShadowGrouping 1.0 requires over 1 and 7 hours for $\mathrm{H}_2\mathrm{O}$ and $\mathrm{NH}_3$, version 1.1 reduces these times to approximately 30 seconds and 3 minutes.

We obtain this speed-up without compromising on precision.
\Cref{fig:steady_state}(c) plots the empirical \acf{RMSE} of the $\mathrm{NH}_3$ ground-state energy estimation against the number of shots for both versions. 
Up to the steady-state transition point (dashed vertical line), the algorithms generate identical schemes, with any deviations resulting only from statistical sampling. 
Beyond this threshold, the \ac{RMSE} trajectories remain indistinguishable within statistical error bars. 
This consistency was reproduced across the entire benchmark set (see \cref{fig:app_steady_state_benchmark} in the Appendix).

\textit{Pool quality.---} To demonstrate that adaptive group generation reduces shot noise, we isolate the group-generation phase and compare the resulting ShadowGrouping measurement pool against those of standard static protocols. 
To ensure a fair comparison and isolate the effects of pool construction, we apply an identical global shot allocation optimization to all pools. 

We formalize this as a convex minimization over the probability simplex $\Delta_{\mathcal{G}} \coloneqq \Set[\big]{K\in [0,1]^{\mathcal{G}}\given \sum_g K_g=1}$ of the fraction of the budget $K_gB$ allocated to each group $g$ in a pool with $\mathcal{G}$ elements, 
\begin{equation}
    K^*\coloneqq \argmin_{K\in\Delta_{\mathcal{G}}} \sum_{i=1}^M \frac{\abs{h_i}^2}{N_i(K)},
\label{eq:global_opt_problem_form}
\end{equation}
where $N_i(K) \equiv B \sum_{g: P_i \in Q_g} K_g$. 
The final number of shots allocated to Pauli string $P_i$ is at least $\lfloor N_i(K^{*})\rfloor$, with the remaining shots due to the rounding being allocated using a largest-fraction rule.
This diagonal variance proxy~\cite{Crawford21,overlappedgrouping2023} uses the bound $\var(P_i) = 1 - \expval{P_i}^2 \leq 1$ and neglects inaccessible inter-string covariances. 
We minimize it with entropic mirror descent~\cite{NemirovskiYudin83,BeckTeboulle03} and certify near-optimality with the Frank--Wolfe gap~\cite{FrankWolfe56,Jaggi13}.

We benchmark against protocols spanning coefficient-informed (\acf{SI}~\cite{Crawford21}, \acf{OGM}~\cite{overlappedgrouping2023}) and commutativity-focused (\acf{LDF}~\cite{Verteletskyi20}) rankings, as well as disjoint (\acs{SI}~\cite{Crawford21}, \acs{LDF}~\cite{Verteletskyi20}) and overlapping (\acs{OGM}~\cite{overlappedgrouping2023}, Repacking~\cite{Rowland26, AEQuO:2023}) groupings, alongside the adaptively generated pools from \acf{DeRP}~\cite{HuangKuengPreskill21}. 
Further details on the protocols are provided in Appendix~\ref{subsec:alternative_measurement_protocols}. 
Pool quality is measured using the exact \ac{RMSE} $\sigma_\exact(N)$ defined by
\begin{equation}
    \begin{split}
    \sigma_\exact(N)^2 \coloneqq 
	&\sum_{i,j: N_i,N_j > 0} h_i h_j \cov(P_i, P_j) \frac{N_{i \wedge j}}{N_i N_j} 
    \\
    &+ \left(\sum_{i : N_i = 0} h_i \expval{P_i}\right)^2, 
    \end{split}
\label{eq:stdev_exact}
\end{equation}
where $N_{i \wedge j}$ counts joint shots of $P_i$ and $P_j$. 
The \ac{RMSE} $\sigma_\exact(N)$ includes expectation values and covariances evaluated with the statevector of the exact ground state.

\begin{figure*}[t]
    \centering
    \includegraphics[width=\textwidth]{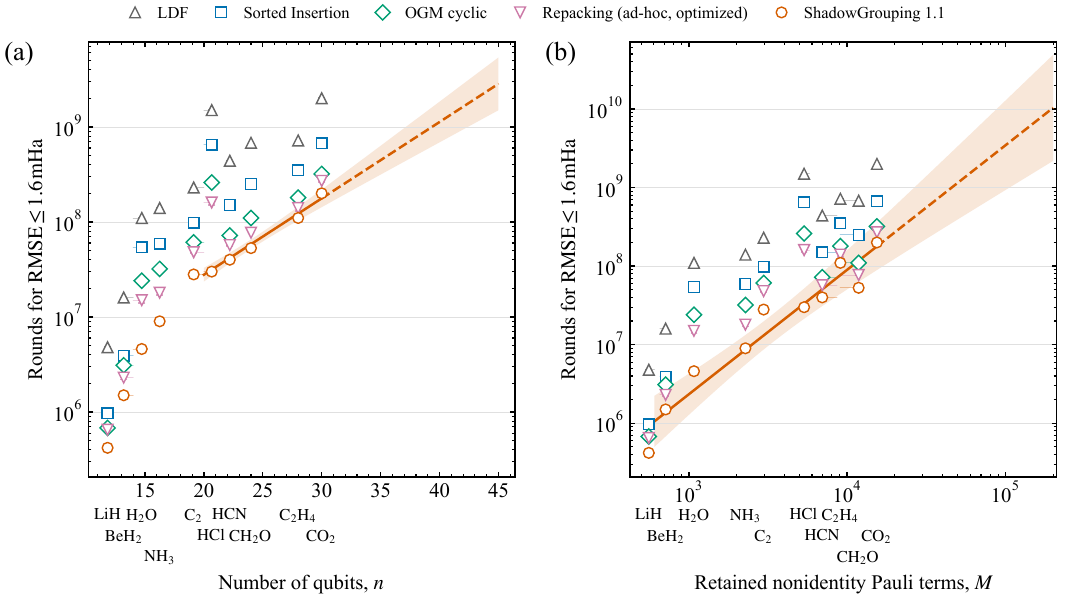}
\caption{Extended benchmark of scalable single-qubit-basis measurement protocols on a set of $10$ molecular Hamiltonians in the minimal STO-3G basis with between $12$ and $30$ spin-orbitals/qubits (a) and between 657 and 15,421 Pauli strings (b). Extrapolation analysis of the number of shots for exact \ac{RMSE}~\eqref{eq:stdev_exact} to reach chemical precision (1.6 mHa) predicts $O(\sim 10^9)$ shots for 40 qubits (a) and 100,000 Pauli strings (b).}
    \label{fig:extended_benchmark}
\end{figure*}

\Cref{fig:pool_and_optimization}(a) illustrates that the ShadowGrouping and \acs{DeRP} pools yield the lowest statistical error for $\mathrm{NH}_3$, indicating the higher quality of their adaptively generated groups. 
This stems from their allocation-informed approach: as a Pauli string accumulates samples, its relative priority diminishes, allowing undersampled strings to dictate subsequent shots. 
The resulting pool is highly diverse and, hence, provides a good basis for the global optimization of the shot allocation.
Moreover, the size of this pool is only a few times the number of Hamiltonian strings (see \cref{fig:pool_sizes} in the Appendix), consistent with results reported in Refs.~\cite{Zhang2023,Kvantify26}. 
Similar trends hold across the entire benchmark set (see \cref{fig:app_pool_benchmark} in the Appendix).

\textit{Intrinsic allocation optimality.---}ShadowGrouping allocates shots iteratively, bypassing the global optimization required by two-step frameworks. 
To determine if this greedy allocation is globally suboptimal, we isolate the allocation step by optimizing the shot distribution over the generated pool to minimize the $\ell_1$-norm $\lpnorm[1]{\vec{h}'}$ from \cref{eq:h_prime}, including also a tentative truncation of low-coefficient Pauli strings to exploit a bias-variance trade-off. 
We denote this globally optimized variant as ShadowGrouping 2.0 (SG 2.0); we benchmark it against iterative versions SG 1.0 and SG 1.1, plus local-Clifford classical shadows (\acs{RP})~\cite{Huang20}, its targeted biased variant \acf{AP}~\cite{Hadfield21} and all protocols from \cref{fig:pool_and_optimization}(a).

\Cref{fig:pool_and_optimization}(b) presents the \ac{RMSE} of the estimate $\hat{E}$ of the $\mathrm{NH}_3$ ground-state energy $E_0$. 
Consistent with recent literature~\cite{Gresch2025, Kvantify26}, ShadowGrouping maintains the steepest statistical noise reduction. 
In the low-shot regime ($<1000$ shots), version 2.0 yields a lower error by effectively truncating low-coefficient strings. 
However, at larger budgets, all three variants converge to indistinguishable performance across all benchmarked molecules. 
While \acs{DeRP} generates a competitive pool, its error decreases more slowly than ShadowGrouping, which allocates shots more efficiently.

We attribute the intrinsic optimality of the purely iterative versions to an observed self-correcting feedback loop: 
undersampled strings rise in priority in the next iteration, which drives the empirical shot distribution to the global optimum. 
Meanwhile, version 2.0's low-shot advantage arises from truncation: 
the small bias is outweighed by the reduced variance.
Truncated strings are only completely omitted if they have small coefficients and high incompatibility with dominant bases, though. 
Otherwise, they are still sampled ``for free'' alongside commuting high-coefficient strings.

\textit{Extended benchmark.---}The steady-state group generation enables molecular benchmarks in the STO-3G basis extending to $30$ qubits while retaining ShadowGrouping's sampling performance (\cref{fig:extended_benchmark}).
For $\mathrm{CO}_2$, comprising approximately 15,000 $30$-qubit strings, the exact ground-state shot-noise \ac{RMSE} reaches $1.6$ mHa in $2 \times 10^8$ shots. 
These results use only single-qubit measurement bases and no state-dependent information in constructing the measurement scheme; exact expectation values and covariances were used solely to assess its performance. 
Only practically scalable measurement protocols were considered in this extended benchmark, hence the exclusion of shot-by-shot protocols like DeRP~\cite{HuangKuengPreskill21} or AEQuO~\cite{AEQuO:2023}.

Extrapolations within this benchmark family suggest sampling requirements of order $10^9$ shots at $40$ qubits or 100,000 Pauli strings. 
At an illustrative sustained repetition rate of $10^4$ shots/s~\cite{Huggins21EfficientNoiseResilient}, the $\mathrm{CO}_2$ and extrapolated budgets correspond to approximately $6$ and $28$ hours of sampling, respectively. 
These times motivate experimental investigation of high-precision energy estimation on fast solid-state quantum hardware.

These estimates describe statistical precision for minimal-basis Hamiltonians. 
Chemically accurate predictions require control of basis-set, preparation, and hardware errors, while complete algorithms incur additional optimization and error-mitigation costs. 
Larger-basis resource assessments therefore remain an important complementary perspective~\cite{Gonthier22}. 
Establishing quantum advantage further requires comparison with competitive classical methods for the same task. 
Within this scope, our results show that scalable measurement design can reduce the resource requirements of near-term quantum simulation. 

\textit{Conclusion.---}ShadowGrouping already achieved the fastest shot-noise reduction in Pauli-basis energy estimation with single-qubit measurement bases for small molecular Hamiltonians. 
We have improved its scalability to the point of enabling the extension of the chemical-precision benchmark up to $30$ qubits. 
The results of these extended benchmarks can potentially be further improved in two ways. 
First, the qubit-wise commutativity assumption may be relaxed~\cite{Gokhale20, Crawford21, AEQuO:2023, VanKirk24, Rowland26, Jena19, Yen20} to reduce the measurement burden at least twofold~\cite{Kvantify26}. 
However, one must keep the resulting circuit depth overhead manageable for \ac{NISQ} hardware while preserving the scalability of the classical preprocessing stage that gives rise to the measurement scheme. 
Second, covariance information collected throughout the quantum simulation to tailor the scheme to the reference state~\cite{AEQuO:2023,Yen23,GreschTepeKliesch25,GarciaPerez21LearningtoMeasure,Korhonen26LOCS} and symmetry structure~\cite{Chen26Symmetries,Koizumi26FasterQAMultipleObs} may be incorporated in the measurement protocol. 
At the hardware level, ensuring widespread availability of control architectures that support parametric compilation and fast basis changes to minimize classical-quantum communication latency for mere single-qubit basis changes~\cite{Arrasmith23Rigetti} would be valuable not only for ShadowGrouping but also for shadow-estimation-based protocols~\cite{Huang20,Elben23RandomizedToolbox}.

\textit{Acknowledgments.---}This work has been funded 
by the German Federal Ministry of Research, Technology and Space (BMFTR) within the research program ``Quantum Systems'' via the joint project QUBE (grant No.\ 13N17149/01N124235B), 
by the Deutsche Forschungsgemeinschaft (DFG, German Research Foundation) within the Emmy Noether program (grant number 441423094), and
by Fujitsu Germany GmbH as part of the endowed professorship ``Quantum Inspired and Quantum Optimization.''

\textit{AI Use Disclosure.---}
We have used OpenAI's GPT-6.1 Sol (model ID: gpt-6.1-sol) to assist in algorithm optimization and coding. 
All resulting code modifications were manually verified, tested against reference cases, and checked
for physical and numerical correctness by the authors prior to generating the data presented in this work. We also acknowledge the use of Anthropic's Claude Fable 5.1 (model ID: claude-fable-5-1) for manuscript refinement and final text revision. 
The authors take full responsibility for the content.

\textit{Data availability.---}The code used for the numerical experiments in this work, including the implementation of the three variants of ShadowGrouping as well as of all other measurement protocols against which ShadowGrouping was benchmarked, is publicly available on GitLab~\cite{shadowgrouping_repo}. This repository also includes all molecular Hamiltonians considered. 


\clearpage
\newgeometry{top=2.5cm,bottom=3cm,left=4cm,right=4cm}
\onecolumngrid

\setcounter{section}{0}
\setcounter{subsection}{0}
\setcounter{equation}{0}
\setcounter{figure}{0}
\setcounter{table}{0}
\setcounter{secnumdepth}{2}
\renewcommand{\thesection}{\Roman{section}}
\renewcommand{\thesubsection}{\Alph{subsection}}
\renewcommand{\theequation}{S\arabic{equation}}
\renewcommand{\thefigure}{S\arabic{figure}}
\renewcommand{\thetable}{S\arabic{table}}

\def\theHsection{supp.\arabic{section}}
\def\theHsubsection{supp.\arabic{section}.\arabic{subsection}}
\def\theHequation{supp.\arabic{equation}}
\def\theHfigure{supp.\arabic{figure}}
\def\theHtable{supp.\arabic{table}}

\acresetall

\pdfbookmark[0]{Appendix}{appendix}
\begin{center}
    {\Large\bfseries Appendix\par}
\end{center}

\SGAppendixContents

\SGAppendixSection{Steady-state group generation}{sec:steady_state_group_generation}

\SGAppendixSubsection{Overview}{subsec:steady_overview}

The original version of ShadowGrouping~\cite{Gresch2025} generates the measurement scheme sequentially, one measurement group per shot, until the prescribed shot budget has been exhausted. 
For every shot, the group is chosen from a ranking that depends on the current numbers of samples allocated to each of the Pauli strings. Although this sequential construction is central to the adaptivity of ShadowGrouping, generating a group for every shot explicitly can become computationally expensive when the total shot budget is large.

The steady-state group-generation method avoids explicitly generating the entire scheme. ShadowGrouping is run one shot at a time only during a transient regime. We monitor the empirical distribution of the generated measurement groups and stop the explicit construction once this distribution satisfies two convergence criteria:
\begin{enumerate}
    \item{The probability mass of groups that did not occur in the preceding window is sufficiently small.}
    \item{The relative frequencies of groups occurring in both the preceding and current windows are sufficiently similar.}
\end{enumerate}
By ``window'' we mean a block of consecutive shots of the explicit group generation. 
The $j^{\rm{th}}$ window is described by a histogram $C^{(j)} = \{ C_g \}_{g=1}^{G_j}$ where $C_g$ is the number of shots for which group $g$ was generated within this window.
The first criterion is deliberately one-sided: it tests whether the discovery of new groups has saturated. Groups that occurred in the preceding window but disappear from the current window are not penalized. Once both criteria are satisfied, the count histogram from the current window is frozen and used as a steady-state block for the remainder of the budget. 

Throughout this section, \(\beta\in(0,1)\) denotes the tolerance hyperparameter, and we set
\begin{equation}
    c_\beta \coloneqq \sqrt{2\log(1/\beta)},
    \label{eq:steady_c_beta}
\end{equation}
which takes a form that resembles the dependence of Bernstein-inequality bounds on the inconfidence parameter~\cite{Bernstein24}. Across all numerical simulations, \(\beta=0.01\). Unless otherwise specified, all notation and definitions in this appendix follow those of the main text.

\SGAppendixSubsection{Initialization and selection of the window width}{subsec:steady_window_sizing}

The steady-state group generation progresses through three phases:

\paragraph{Initial coverage window.}
The first window has no predetermined width. Starting from an empty measurement scheme (i.e., all $N_i=0$), groups are generated explicitly until every Pauli string has been measured at least once, i.e., until
\begin{equation}
    N_i>0 \qquad \text{for all } i\in\{1,\ldots,M\}.
    \label{eq:steady_initial_coverage}
\end{equation}
Let \(W_1\) be the realized width of this initial coverage window, and let \(C^{(1)}=\{C_g^{(1)}\}_g\) be its group-count histogram. For a generic histogram \(C=\{C_g\}_g\) containing \(W_C=\sum_g C_g\) shots, we define the empirical estimate of the R\'{e}nyi-2 effective support~\cite{Acharya14} as
\begin{equation}
    \widehat S_{\mathrm{eff}}(C)
    \coloneqq
    \frac{W_C^2}{\sum_g C_g^2}.
    \label{eq:steady_empirical_effective_support_general}
\end{equation}
After the initial coverage window, the first fixed window width is set to
\begin{equation}
    W
    =
    \max\!\left\{
        M,
        \left\lceil
            c_\beta^2\widehat S_{\mathrm{eff}}\!\left(C^{(1)}\right)
        \right\rceil
    \right\}.
    \label{eq:steady_initial_fixed_width}
\end{equation}
The initial coverage window only initializes \(W\); it is not compared with a later window in either convergence test.

\paragraph{Sizing phase.}
The allocator then generates a complete window of exactly \(W\) shots. If \(C\) denotes the histogram in this window, the width required by its observed effective support is
\begin{equation}
    W_{\mathrm{required}}(C)
    \coloneqq
    \left\lceil
        c_\beta^2\widehat S_{\mathrm{eff}}(C)
    \right\rceil.
    \label{eq:steady_required_width}
\end{equation}
If \(W<W_{\mathrm{required}}(C)\), the window width is doubled and a fresh window of the enlarged width is generated. The completed smaller window remains part of the overall measurement scheme and of the accumulated pool of groups, but it is not retained as a reference window for a convergence comparison.

The sizing phase ends when a window satisfies
\begin{equation}
    W\geq W_{\mathrm{required}}(C).
    \label{eq:steady_sizing_condition}
\end{equation}
This window is stored as the preceding reference window, and the allocator enters the checking phase. The convergence criteria are not yet evaluated: one additional complete window of the same width \(W\) must be generated.

\subparagraph{Motivating the use of R\'{e}nyi-2 effective support}

To motivate the dependence on the effective support, consider an idealized stationary model in which the groups in a window are independent draws from a fixed distribution \(p=(p_g)_g\). The window histogram would then obey
\begin{equation}
    (C_g)_g\sim\operatorname{Multinomial}(W,p),
    \label{eq:steady_multinomial_model}
\end{equation}
and the empirical frequencies \(\widehat p_g=C_g/W\) would fluctuate around
\(p_g\). The R\'{e}nyi-2 effective support of \(p\) is
\begin{equation}
    S_{\mathrm{eff}}(p)
    \coloneqq
    \frac{1}{\sum_g p_g^2}.
    \label{eq:steady_true_effective_support}
\end{equation}
If \(p\) is uniform on \(k\) groups, then
\begin{equation}
    \sum_g p_g^2=\frac{1}{k},
    \qquad
    S_{\mathrm{eff}}(p)=k.
\end{equation}
For a nonuniform distribution, \(S_{\mathrm{eff}}\) acts as an effective number of appreciably populated groups: it is small when the probability mass is concentrated on a few groups and larger when the mass is broadly distributed.

\vspace{0.5cm}

\paragraph{Checking phase.}
At the end of every new checking window, the sizing condition~\eqref{eq:steady_sizing_condition} is evaluated again using the effective support of the current window. If it fails, \(W\) is doubled, the stored reference window is discarded, and the allocator returns to the sizing phase. If it holds, the convergence criteria described below are evaluated between the preceding and current windows.

Consequently, although the widths of the initial and sizing windows may differ, every actual convergence comparison is performed between two consecutive, complete windows of the same width \(W\). If a comparison fails while the sizing condition remains satisfied, the current window becomes the preceding window for the next comparison, and the allocator generates a new window with the same width \(W\).

\SGAppendixSubsection{Saturation of new-group discovery}{subsec:steady_new_group_mass}

Let \(C^{(\mathrm{prev})}\) and \(C^{(\mathrm{curr})}\) be the group-count histograms in two consecutive checking windows, each of width \(W\), and define their supports as
\begin{equation}
    \mathcal S_{\mathrm{prev}}
    \coloneqq \supp\!\left(C^{(\mathrm{prev})}\right),
    \qquad
    \mathcal S_{\mathrm{curr}}
    \coloneqq \supp\!\left(C^{(\mathrm{curr})}\right).
\end{equation}
The new-group mass is
\begin{align}
    m_{\mathrm{new}}
    &\coloneqq
    1-
    \frac{1}{W}
    \sum_{g\in
        \mathcal S_{\mathrm{prev}}\cap\mathcal S_{\mathrm{curr}}}
        C_g^{(\mathrm{curr})}
    \label{eq:steady_new_mass_intersection}\\
    &=
    \frac{1}{W}
    \sum_{g\in
        \mathcal S_{\mathrm{curr}}\setminus\mathcal S_{\mathrm{prev}}}
        C_g^{(\mathrm{curr})}.
    \label{eq:steady_new_mass_difference}
\end{align}
Thus, \(m_{\mathrm{new}}\) is the fraction of shots in the current window assigned to groups that did not occur in the preceding one. Moreover, it is intentionally directional: no analogous penalty is assigned to groups that occurred in the preceding window but not in the current one.

Even in a locally stationary regime, a group with small probability may be absent from one finite window and present in the next. The resulting apparent new-group mass defines a finite-window noise floor. We estimate this noise floor by dividing the current window chronologically into a first part and a second part. Their widths are
\begin{equation}
    W_{\mathrm a}=\left\lfloor\frac{W}{2}\right\rfloor,
    \qquad
    W_{\mathrm b}=W-W_{\mathrm a}
                  =\left\lceil\frac{W}{2}\right\rceil.
    \label{eq:steady_half_widths}
\end{equation}
Let \(C^{(\mathrm a)}\) and \(C^{(\mathrm b)}\) be the corresponding histograms, with supports \(\mathcal S_{\mathrm a}\) and
\(\mathcal S_{\mathrm b}\). The split-window new-group mass is
\begin{equation}
    m_{\mathrm{split}}
    \coloneqq
    1-
    \frac{1}{W_{\mathrm b}}
    \sum_{g\in\mathcal S_{\mathrm a}\cap\mathcal S_{\mathrm b}}
        C_g^{(\mathrm b)}.
    \label{eq:steady_split_new_mass}
\end{equation}
It is the fraction of the second part occupied by groups absent from the first part.

The threshold for the new-group mass is set by adding a Bernstein-type margin to this empirical noise floor:
\begin{align}
    \epsilon_{\mathrm H}
    &\coloneqq
    \sqrt{
        \frac{\log(2/\beta)}{2W_{\mathrm b}}
    },
    \label{eq:steady_hoeffding_margin}\\
    \tau_{\mathrm{new}}
    &\coloneqq
    \min\!\left\{1,\,
        m_{\mathrm{split}}+\epsilon_{\mathrm H}
    \right\}.
    \label{eq:steady_new_mass_threshold}
\end{align}
The new-group-discovery criterion is satisfied when
\begin{equation}
    m_{\mathrm{new}}\leq\tau_{\mathrm{new}}.
    \label{eq:steady_new_mass_criterion}
\end{equation}

\SGAppendixSubsection{Stabilization of frequencies on common support}{subsec:steady_shared_tv}

The second criterion tests if the relative frequencies of the groups that occur in both windows have stabilized. Let
\begin{equation}
    \mathcal S_{\cap}
    \coloneqq
    \mathcal S_{\mathrm{prev}}\cap\mathcal S_{\mathrm{curr}}
\end{equation}
be the common support, and define the total counts restricted to this support as
\begin{equation}
    A_{\mathrm{prev}}
    \coloneqq \sum_{g\in\mathcal S_{\cap}}C_g^{(\mathrm{prev})},
    \qquad
    A_{\mathrm{curr}}
    \coloneqq \sum_{g\in\mathcal S_{\cap}}C_g^{(\mathrm{curr})}.
\end{equation}
After separately normalizing the two histograms on the common support, their total-variation distance is
\begin{equation}
    d_{\mathrm{TV,shared}}
    \coloneqq
    \frac{1}{2}
    \sum_{g\in\mathcal S_{\cap}}
    \abs*{
        \frac{C_g^{(\mathrm{prev})}}{A_{\mathrm{prev}}}
        -
        \frac{C_g^{(\mathrm{curr})}}{A_{\mathrm{curr}}}
    }.
    \label{eq:steady_shared_tv}
\end{equation}

The effective support used in the frequency threshold is evaluated from the current window:
\begin{equation}
    \widehat S_{\mathrm{eff}}
    \coloneqq
    \widehat S_{\mathrm{eff}}\!\left(C^{(\mathrm{curr})}\right)
    =
    \frac{W^2}{\sum_g\left(C_g^{(\mathrm{curr})}\right)^2}.
    \label{eq:steady_current_effective_support}
\end{equation}
The frequency-stabilization threshold is
\begin{equation}
    \tau_{\mathrm{TV}}
    \coloneqq
    \min\!\left\{1,\,
        c_\beta\sqrt{\frac{\widehat S_{\mathrm{eff}}}{W}}
    \right\},
    \label{eq:steady_tv_threshold}
\end{equation}
and the criterion is satisfied when
\begin{equation}
    d_{\mathrm{TV,shared}}\leq\tau_{\mathrm{TV}}.
    \label{eq:steady_tv_criterion}
\end{equation}

The finite-window tolerance grows as \(\sqrt{\widehat S_{\mathrm{eff}}/W}\), where $\hat{S}_{\rm{eff}}$ in the numerator accounts for the effective number of appreciably populated groups and the denominator accounts for the usual $\sim 1/\sqrt{N}$ shot-noise scaling for $N$ samples.

\SGAppendixSubsection{Declaration of steady-state regime and allocation of the remaining budget}{subsec:steady_freezing}

The steady-state regime is declared to be attained only when the two criteria are simultaneously satisfied:
\begin{equation}
    d_{\mathrm{TV,shared}}\leq\tau_{\mathrm{TV}}
    \qquad\text{and}\qquad
    m_{\mathrm{new}}\leq\tau_{\mathrm{new}}.
    \label{eq:steady_joint_criterion}
\end{equation}
The histogram of the current window is then frozen as the steady-state block. If a finite total allocation remains, complete repetitions of this block reproduce its integer group counts exactly. If the remaining number of shots contains only part of a block, the frozen counts are scaled proportionally to the requested partial-block size. Their integer parts are taken first, and the remaining shots are assigned by deterministic largest-remainder rounding. Thus, the allocator repeats the empirical count distribution of the steady-state window; it does not retain or reproduce
the chronological order in which the groups originally appeared within that window.

\SGAppendixSubsection{Frozen-window coverage and possible adjustment of $\beta$}{subsec:beta_adjustment}

Freezing the measurement window can leave some Pauli strings uncovered in the steady-state regime. For a string measured only during the transient, its sample count $N_i$ then remains fixed as the total shot budget increases, potentially producing a nonzero asymptotic \ac{RMSE} floor. Retaining its transient samples preserves the unbiasedness of its expectation-value estimator, but does not eliminate the residual statistical uncertainty. Interleaving additional iterative group-generation shots between repeated windows could alleviate this limitation. However, the associated overhead reduced the runtime savings in our initial implementation, motivating the use of a fixed window in ShadowGrouping 1.1.

To detect potentially problematic windows, we monitor the uncovered coefficient mass
\[
    \mu_{\mathcal U}=\sum_{i\in\mathcal U}\abs{h_i},
\]
where $\mathcal U$ contains the set of Pauli strings absent from the frozen window. This provides a state-independent bound on the magnitude of the bias that would arise from omitting these terms. When their transient samples are retained, with $N_i^{\mathrm{tr}}\geq 1$, the asymptotic standard deviation instead satisfies
\[
    \sigma_{\mathrm{floor}}
    \leq
    \sum_{i\in\mathcal U}
    \frac{\abs{h_i}}{\sqrt{N_i^{\mathrm{tr}}}}
    \leq \mu_{\mathcal U}.
\]
If the uncovered mass exceeds the error budget allocated to incomplete window coverage, group generation is repeated with a smaller tolerance $\beta$, and coverage is checked again. This budget must account for any bias due to Hamiltonian pre-truncation (considered only in the extended benchmark set) and leave room for the finite-shot uncertainty of the remaining terms.

We used $\beta=0.01$ throughout the benchmarks. For the Hamiltonians in the standard five-molecule benchmark set, the frozen window covers all Pauli strings for $\rm{H}_2$, $\rm{LiH}$, $\rm{BeH}_2$ and $\rm{H}_2\rm{O}$, but not for $\rm{NH}_3$, where a total of $213$ Pauli strings are not covered by the steady-state window, though the corresponding total coefficient mass $\mu_{\mathcal{U}}$ is of just $1.95 \times 10^{-4}$ Ha, and the reported variance-floor bound gives $\sigma_{\mathrm{floor}}\leq1.88\times10^{-4}\,\mathrm{Ha}$. Similarly, in the extended benchmark set, for the $30$-qubit $\mathrm{CO}_2$ Hamiltonian, $44$ of the $15421$ retained terms (after pre-truncation, as discussed in Appendix~\ref{subsec:hamiltonian_benchmark_sets}) are absent from the frozen window, but all were measured during the transient. Their total coefficient mass is $\mu_{\mathcal U}=2.73\times10^{-4}\,\mathrm{Ha}$, and the reported variance-floor bound gives $\sigma_{\mathrm{floor}}\leq1.50\times10^{-4}\,\mathrm{Ha}$. Including the pre-truncation bias of $2.83\times10^{-9}\,\mathrm{Ha}$ (evaluated using the exact ground state) leaves the asymptotic \ac{RMSE} bound well below the $1.6\times10^{-3}\,\mathrm{Ha}$ target. Thus, incomplete frozen-window coverage does not prevent chemical precision in these examples since the Hamiltonian coefficients stretch over several orders of magnitude, often well below chemical precision.

\SGAppendixSubsection{Comparison of runtimes across extended benchmark set}{subsec:extended_runtime_comparison}

\begin{figure}[htbp]
    \centering
    \includegraphics[width=\textwidth]{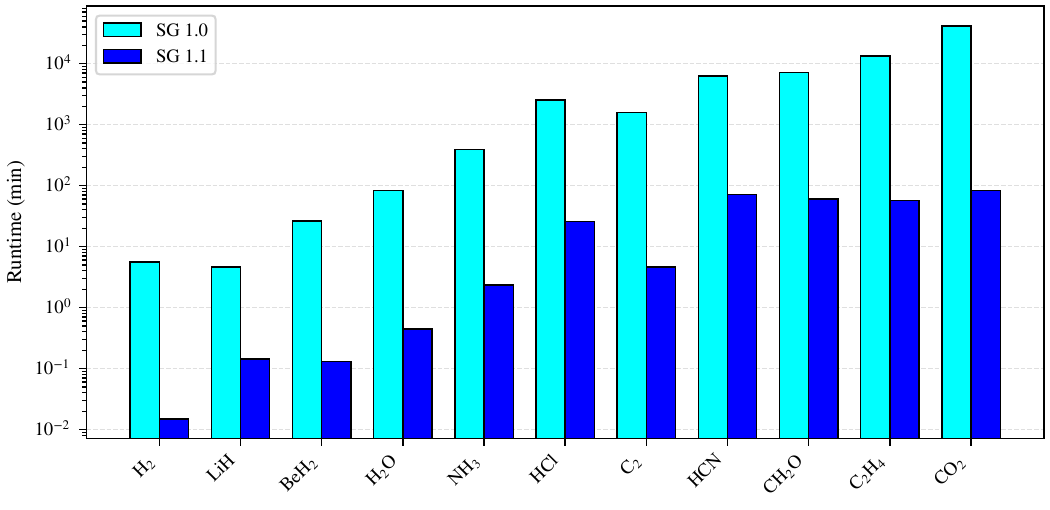}
    \caption{
    Preprocessing runtimes of ShadowGrouping versions 1.0 and 1.1 to generate measurement scheme to attain chemical precision ($1.6$ mHa) across extended benchmark set, confirming enhanced scalability of version 1.1. These runtimes were estimated using a laptop with the hardware specifications given in Appendix~\ref{subsec:numerical_simulations}.}
    \label{fig:runtime_comparison}
\end{figure}

We reproduce the runtime comparison between versions 1.0 and 1.1 of ShadowGrouping from Fig.~\ref{fig:steady_state}(b) of the main text to the whole extended benchmark set. \Cref{fig:runtime_comparison} confirms the savings of at least one order of magnitude when using version 1.1 instead of version 1.0. For both versions, only the time spent generating the measurement group pools is considered, excluding initialization overhead such as importing Python packages (e.g., NumPy). The main difference between the two versions lies in their stopping criteria. In version 1.1, the algorithm terminates the explicit generation of measurement groups once the steady-state regime is reached, while version 1.0 continues generating measurement groups shot by shot until the required shot budget is reached. Given the substantial runtimes of ShadowGrouping 1.0 for the largest molecules of this extended benchmark set, such values were estimated through extrapolation of the ShadowGrouping 1.1 runtimes.

\clearpage

\SGAppendixSection{Global optimization of shot allocation}{sec:global_optimization}

\SGAppendixSubsection{Continuous allocation over a fixed pool of measurement groups}{subsec:global_continuous_problem}

After a pool of measurement groups has been constructed, the total shot budget can be redistributed globally over that pool. In ShadowGrouping 2.0, the pool is the set of distinct groups generated by ShadowGrouping 1.1 until reaching the steady-state regime. The global optimization therefore changes the numbers of repetitions assigned to the available groups, but does not generate new groups.

Consider the incidence matrix
\begin{equation}
    \boldsymbol{\Gamma}_{i,g}
    =
    \begin{cases}
        1, & \text{if } P_i \in Q_g,\\
        0, & \text{otherwise}.
    \end{cases}
    \label{eq:global_incidence_matrix}
\end{equation}
Because the pool of groups may be overlapping, a Pauli string can occur in several columns of $\boldsymbol{\Gamma}$. Let \(B\) be the total number of shots and let \(K_g\) be the fraction of this budget assigned to group \(g\). The allocation vector belongs to the probability simplex
\begin{equation}
    \Delta_{\mathcal{G}}
    =
    \Set*{
        K\in\RR^{\mathcal{G}}\given
        K_g\geq0,\quad\sum_{g=1}^{\mathcal{G}}K_g=1
    },
    \label{eq:global_simplex}
\end{equation}
where $\mathcal{G}$ is the size of the pool of measurement groups. The relaxed number of repetitions of group \(g\) is \(x_g=BK_g\), and the effective number of samples of \(P_i\) is
\begin{equation}
    N_i(K)
    =B\chi_i(K),
    \qquad
    \chi_i(K) \coloneqq \sum_{g:\,P_i \in Q_g}K_g .
    \label{eq:global_effective_counts}
\end{equation}

We minimize an objective of the power-law form:
\begin{equation}
    \min_{K\in\Delta_\mathcal{G}}F_p(K),
    \qquad
    F_p(K)
    =\sum_{i=1}^{M}\frac{a_i}{N_i(K)^p}.
    \label{eq:global_power_objective}
\end{equation}
Two choices are considered:
\begin{align}
    F_{\mathrm{L1}}(K)
    &=
    \sum_{i=1}^{M}\frac{\abs{h_i}}{\sqrt{N_i(K)}},
    &a_i&=\abs{h_i},
    &p&=\frac{1}{2},
    \label{eq:global_bernstein_objective}\\
    F_{\mathrm{var}}(K)
    &=
    \sum_{i=1}^{M}\frac{\abs{h_i}^2}{N_i(K)},
    &a_i&=\abs{h_i}^2,
    &p&=1.
    \label{eq:global_variance_objective}
\end{align}
The first objective is the one used in ShadowGrouping 2.0. Indeed, defining
\begin{equation}
    h_i' \coloneqq \frac{\abs{h_i}}{\sqrt{N_i}},
\end{equation}
we have \(F_{\mathrm{L1}}=\lpnorm[1]{\vec{h}'}\), which is the quantity entering the Bernstein-inequality-based~\cite{Bernstein24} energy-deviation guarantee underlying the ShadowGrouping weight function~\cite{Gresch2025}. 
The second objective is the diagonal variance proxy~\cite{Crawford21,overlappedgrouping2023} used in the comparison of pools of measurement groups in the main text: it neglects covariances between different Pauli estimators and uses \(\var(P_i)=1-\expval{P_i}^2\leq1\).

The function \(z\mapsto z^{-p}\) is convex on \(z>0\) for every \(p>0\), and each \(N_i(K)\) is affine in \(K\). Consequently,
\cref{eq:global_power_objective} is a convex optimization problem on its finite domain. It is understood as having value \(+\infty\) if an observable with \(a_i>0\) has \(N_i=0\). The implementation adds a numerical denominator regularization of \(10^{-12}\) when evaluating the relaxed objective and its gradient.

\SGAppendixSubsection{Mirror descent on the probability simplex}{subsec:global_mirror_descent}

A standard additive gradient step of the form
\begin{equation}
    K_g^{(t+1)}
    =K_g^{(t)}-\eta_t\nabla_gF_p(K^{(t)})
\end{equation}
where $\eta_t$ denotes the step size at iteration $t$, does not preserve the simplex constraints. This update can produce negative components and does not, in general, preserve normalization. Although one could project every iterate back onto the simplex, we instead use mirror descent, whose iterates remain on the simplex.

Mirror descent~\cite{NemirovskiYudin83,BeckTeboulle03} is obtained by choosing a strictly convex \emph{mirror potential}. For the probability simplex, we use
\begin{equation}
    \psi(K)=\sum_{g=1}^{\mathcal{G}}K_g\log K_g.
    \label{eq:global_negative_entropy}
\end{equation}
Its gradient maps the allocation from the original, or primal, space to dual coordinates:
\begin{equation}
    y_g=\nabla_g\psi(K)=1+\log K_g.
    \label{eq:global_mirror_map}
\end{equation}
An ordinary additive gradient step is then performed in the dual space:
\begin{equation}
    y_g^{(t+1)}
    =y_g^{(t)}-\eta_t\nabla_gF_p(K^{(t)}).
    \label{eq:global_dual_gradient_step}
\end{equation}
Mapping back through the inverse mirror map and imposing normalization gives the exponentiated-gradient update
\begin{equation}
    K_g^{(t+1)}
    =
    \frac{
        K_g^{(t)}
        \exp\!\left[-\eta_t\nabla_gF_p(K^{(t)})\right]
    }{
        \sum_{g'=1}^{\mathcal{G}}K_{g'}^{(t)}
        \exp\!\left[-\eta_t\nabla_{g'}F_p(K^{(t)})\right]
    }.
    \label{eq:global_exponentiated_update}
\end{equation}

The exponentiated update preserves non-negativity and normalization. It also has a direct interpretation: groups with more negative gradient components are predicted to reduce the objective more strongly and therefore have their weights increased relative to the other groups. From \cref{eq:global_power_objective}, the gradient is
\begin{equation}
    \nabla_g F_p(K) = -Bp \sum_{i:\,P_i \in Q_g} \frac{a_i}{N_i(K)^{p+1}} .
    \label{eq:global_objective_gradient}
\end{equation}

The implementation evaluates \cref{eq:global_effective_counts,eq:global_objective_gradient} using a sparse incidence matrix~\eqref{eq:global_incidence_matrix}. For numerical stability, it centers the gradient according to
\begin{equation}
    \widetilde{\nabla_gF_p}
    =\nabla_gF_p-\innerp{K}{\nabla F_p}.
    \label{eq:global_centered_gradient}
\end{equation}
Adding the same constant to all gradient components leaves the normalized update~\eqref{eq:global_exponentiated_update} unchanged, while reducing the range of its exponential factors.

\SGAppendixSubsection{Initialization and adaptive step size}{subsec:global_initialization_stepsize}

The mirror-descent trajectory uses a deterministic, objective-informed warm start. For each group, defining its aggregate objective weight as
\begin{equation}
    \omega_g \coloneqq \sum_{i:\,P_i \in Q_g}a_i,
    \label{eq:global_group_weight}
\end{equation}
the initial allocation is set to
\begin{equation}
    K_g^{(0)}
    =
    \frac{\omega_g^{1/(p+1)}}
         {\sum_{g'=1}^{\mathcal{G}}\omega_{g'}^{1/(p+1)}}.
    \label{eq:global_warm_start}
\end{equation}
If all aggregate group weights vanish, the initialization is uniform. The implementation optionally supports safe removal of groups with extremely small warm-start weights, while preserving the available coverage of every required Pauli string. This pre-pruning option is disabled in all simulations reported in this work (i.e., \texttt{enable\_pre\_pruning=False}), so the optimization is performed over the complete imported pool of groups.

The initial trial step size is scaled by the gradient:
\begin{equation}
    \eta_{\mathrm{initial}}
    =
    \frac{0.5}
    {\max\!\left\{
        \norm{\widetilde{\nabla F_p}}_\infty,10^{-12}
    \right\}}.
    \label{eq:global_initial_step_size}
\end{equation}
For each update, a trial allocation is constructed using \cref{eq:global_exponentiated_update}. The step is accepted only if it strictly decreases the objective:
\begin{equation}
    F_p(K_{\mathrm{trial}})<F_p(K^{(t)}).
    \label{eq:global_monotonic_acceptance}
\end{equation}
Otherwise, the trial step size is multiplied by \(0.5\) and tested again, for at most 50 backtracking trials. After an accepted update, the next trial step is increased by a factor of \(1.25\). This monotonic backtracking rule adapts the step size to the local objective landscape while retaining the same simplex-preserving mirror update.

\SGAppendixSubsection{Frank--Wolfe gap and near-optimality certificate}{subsec:global_fw_gap}

For a constrained optimum, the gradient need not vanish: a direction that would decrease the objective may point outside the feasible set. As certificate, we use the Frank--Wolfe gap, which quantifies the largest decrease predicted by the linearized objective over the feasible set.

For a differentiable convex function and \(K,K'\in\Delta_\mathcal{G}\),
\begin{equation}
    F_p(K')
    \geq
    F_p(K)+\innerp{\nabla F_p(K)}{K'-K}.
    \label{eq:global_convexity_inequality}
\end{equation}
Setting $K'=K^*$, where $K^*$ is a global minimizer over the pool of groups, gives
\begin{equation}
    F_p(K)-F_p(K^*)
    \leq
    \innerp{\nabla F_p(K)}{K-K^*}
    \leq g_{\mathrm{FW}}(K),
    \label{eq:global_fw_suboptimality}
\end{equation}
where the Frank--Wolfe gap~\cite{FrankWolfe56,Jaggi13} is
\begin{equation}
    g_{\mathrm{FW}}(K)
    \coloneqq
    \max_{S\in\Delta_\mathcal{G}}
    \innerp{\nabla F_p(K)}{K-S}.
    \label{eq:global_fw_gap_definition}
\end{equation}
Because a linear function over the simplex is minimized at one of its vertices,
\begin{equation}
    g_{\mathrm{FW}}(K)
    =
    \innerp{\nabla F_p(K)}{K}
    -\min_g\nabla_gF_p(K).
    \label{eq:global_fw_gap_simplex}
\end{equation}
The gap is non-negative and, by \cref{eq:global_fw_suboptimality}, upper bounds the suboptimality of the current relaxed allocation.

The stopping rule uses the relative gap
\begin{equation}
    g_{\mathrm{FW}}^{(\mathrm{rel})}(K)
    =
    \frac{g_{\mathrm{FW}}(K)}
    {\max\!\left\{
        \abs{F_p(K)},\abs{F_p(K^{(0)})},10^{-300}
    \right\}}.
    \label{eq:global_relative_fw_gap}
\end{equation}
Since the objective is positive and every accepted step decreases it, the denominator is normally \(F_p(K^{(0)})\). Convergence to the Frank--Wolfe gap target $\epsilon_{\mathrm{FW}}=10^{-6}$ certifies that
\begin{equation}
    F_p(K)-F_p(K^*)
    \leq
    10^{-6}
    \max\!\left\{
        \abs{F_p(K)},\abs{F_p(K^{(0)})}
    \right\}.
    \label{eq:global_near_optimality}
\end{equation}
Hence, the converged continuous allocation is optimal up to a relative error of $10^{-6}$ for the selected proxy over the fixed pool of groups.

The certificate concerns the relaxed proxy~\eqref{eq:global_power_objective}, rather than the exact covariance-aware energy variance, and it establishes optimality over the imported pool rather than over the combinatorial set of all possible measurement groups. Furthermore, the subsequent conversion to integer repetitions (see next subsection) is not part of the Frank--Wolfe certificate. Nevertheless, for fixed $\mathcal{G}$, the number of shots redistributed during rounding is bounded independently of \(B\), so the corresponding change in allocation fractions vanishes as \(B\) becomes large. The rounded scheme therefore approaches the certified continuous allocation in the large-budget regime, provided the relevant optimal group weights are not vanishingly small.

All numerical simulations reported in this work executed the mirror-descent optimization until the relative Frank--Wolfe gap~\cite{FrankWolfe56,Jaggi13} target $\epsilon_{\mathrm{FW}}=10^{-6}$ was attained.

\SGAppendixSubsection{Conversion to an integer allocation}{subsec:global_rounding}

After mirror descent, the relaxed repetitions are
\begin{equation}
    x_g^{*}=BK_g^{*}.
\end{equation}
The implementation first rescales $x^*$, if necessary, so that its sum is exactly \(B\), thereby removing numerical normalization drift. It then sets
\begin{equation}
    r_g=\lfloor x_g^*\rfloor,
    \qquad
    L=B-\sum_{g=1}^{\mathcal{G}}r_g,
    \label{eq:global_floor_rounding}
\end{equation}
and distributes the \(L\) leftover shots using either largest-fraction or marginal rounding.

\paragraph{Largest-fraction rounding.}
Define the fractional residual
\begin{equation}
    \rho_g=x_g^*-r_g.
\end{equation}
The leftover shots are assigned in descending order of \(\rho_g\), with deterministic tie-breaking inherited from the original pool ordering. This keeps the integer shots allocation close to the relaxed one.

\paragraph{Marginal rounding.}
The leftover shots are assigned one at a time according to the finite difference of the allocation objective. If the current effective count of Pauli string \(P_i\) is \(N_i>0\), the reduction produced by one additional count is
\begin{equation}
    \Delta_i(N_i)
    =a_i\left[N_i^{-p}-(N_i+1)^{-p}\right].
    \label{eq:global_observable_marginal_gain}
\end{equation}
The marginal score of group \(g\) is obtained by summing the gains of the Pauli strings included in that group:
\begin{equation}
    \Delta_g
    =\sum_{i:\,P_i \in Q_g}\Delta_i(N_i).
    \label{eq:global_group_marginal_gain}
\end{equation}
The group with the largest score receives the next shot, the counts of all Pauli strings measured by it are updated, and the scores are recomputed. Ties are resolved in favor of the group with the largest fractional residual \(\rho_g\).

The marginal scores use only the statistical allocation objective~\eqref{eq:global_power_objective}. A Pauli string with \(N_i=0\) is assigned infinite statistical marginal priority, consistently with the singularity of the untruncated continuous objective.

As noted in the main text, largest-fraction rounding was considered in the global optimization of the shot allocation when comparing pools of measurement groups generated by different protocols (cf. Fig. \ref{fig:pool_and_optimization}(a)). However, in the implementation of ShadowGrouping 2.0 (cf. Fig. \ref{fig:pool_and_optimization}(b)), we considered marginal rounding instead, because it produced lower fluctuations in the empirical RMSE for small numbers of shots (i.e., $N_{\rm{shots}} < 1000$). However, for a sufficiently large $N_{\rm{shots}}$, the differences produced by the choice of rounding strategy are negligible, as we confirmed numerically for ShadowGrouping 2.0 with largest-fraction and marginal rounding.

\SGAppendixSubsection{Optional optimization with truncation}{subsec:global_truncation}

For small shot budgets, requiring every Pauli string to be measured can be suboptimal because many shots may be spent measuring terms with very small coefficients. When the truncation mode is activated, the optimizer searches for a compromise between the statistical error of the measured terms and the systematic error associated with the unmeasured tail. This option is used in ShadowGrouping 2.0.

The truncation scheme proceeds as follows. First, the Pauli strings are sorted in descending order of the Hamiltonian coefficients in the Pauli basis, \(\abs{h_i}\). For a candidate active-set size \(m\), the first \(m\) strings in this ranking are declared active. The active-set sizes are drawn from an approximately geometric grid between the minimum size $m = 1$ and largest $m = M$ (i.e., no truncation). The default number of candidate sizes is
\begin{equation}
    N_{\mathrm{cand}}
    =
    \min\!\left\{
        32,
        \max\!\left[
            2,
            \left\lceil\log_2\!\bigl(\max\{M,2\}\bigr)\right\rceil+1
        \right]
    \right\} \in \{2, \dots, 32\}.
    \label{eq:global_num_truncation_candidates}
\end{equation}
The candidate containing all strings is always included and represents no truncation.

For each candidate, the objective weights of inactive Pauli strings are set to zero and the resulting relaxed problem is solved over the pool of groups. The groups themselves are not restricted to contain only active strings: an inactive term can still be measured incidentally by a group selected for its active terms.

Each candidate allocation is rounded before it is compared with the other candidates. The measured set is determined from the actual integer counts, not merely from the chosen active set. Defining the truncation error as
\begin{equation}
	T(N) \coloneqq \sum_{i:N_i = 0} \abs{h_i},
\end{equation}
the candidate is scored using the complete Hamiltonian through
\begin{equation}
    \Phi_{\mathrm{L1}}(N) =
    \sum_{i:N_i>0}\frac{\abs{h_i}}{\sqrt{N_i}}+T(N),
    \label{eq:global_postrounded_l1_proxy}
\end{equation}
or
\begin{equation}
    \Phi_{\mathrm{var}}(N)=
    \sum_{i:N_i>0}\frac{\abs{h_i}^2}{N_i}+T(N)^2.
    \label{eq:global_postrounded_variance_proxy}
\end{equation}
depending on the choice of the cost function, \eqref{eq:global_bernstein_objective} or~\eqref{eq:global_variance_objective}. The candidate with the smallest full post-rounded objective value is selected.

We distinguish two notions of truncation. \emph{Objective-level truncation} occurs when the selected candidate makes fewer than \(M\) terms active in the relaxed objective. \emph{Actual post-rounded truncation} occurs when a positive-coefficient Pauli string has zero samples in the final integer allocation. These notions need not coincide: an inactive string can be measured incidentally, whereas an active string can receive zero samples after rounding.

\clearpage

\SGAppendixSection{Numerical benchmarks and simulation details}{sec:appendix_numerical_benchmarks}

\SGAppendixSubsection{Alternative measurement protocols}{subsec:alternative_measurement_protocols}
The evaluated measurement protocols encompass diverse grouping and allocation strategies.
\acf{LDF}~\cite{Verteletskyi20} generates disjoint groups by prioritizing strings with the highest degree in the anti-compatibility graph, utilizing uniform shot allocation. 
\acf{SI}~\cite{Crawford21} similarly constructs disjoint groups but ranks strings by coefficient magnitude $\abs{h_i}$, analytically allocating shots proportional to the 2-norm of the vector of group coefficients. 
\acf{OGM}~\cite{overlappedgrouping2023} generates overlapping groups by retaining previously assigned strings in the ranking, with shots allocated via global optimization of the diagonal variance proxy \eqref{eq:global_opt_problem_form}.
We benchmark two variants: \acs{OGM} Cyclic, which prioritizes unmeasured strings, and \acs{OGM} Top-First, which strictly prioritizes the highest-coefficient strings, yielding a more exhaustive pool. 
The Repacking protocols recently introduced in Ref.~\cite{Rowland26} complete the non-overlapping groups generated by \acs{SI}~\cite{Crawford21} in two ways: 
the post-hoc approach merely adds to a group the additional Pauli strings that can be measured in the basis associated with that group but that were not part of its generation; 
the ad-hoc approach completes the measurement basis by adding additional independent generators. 
The latter is similar to the grouping heuristic used in Iterative Coefficient Splitting (ICS)~\cite{Yen23}, a state-informed measurement protocol not considered in these numerical benchmarks. 
We always reoptimize the shot allocation in the ad-hoc variant instead of keeping the \acs{SI} shot allocation, using the diagonal variance proxy \eqref{eq:global_opt_problem_form} as the objective function. 
AEQuO~\cite{AEQuO:2023} constructs overlapping groups in a coefficient-agnostic manner by expanding \acs{LDF} groups with compatible strings from other groups (which we refer to as ``\acs{LDF} Repacking'' in the pool comparison [\cref{fig:pool_and_optimization}(a)] in analogy with the methods of Ref.~\cite{Rowland26}). 
It dynamically allocates shots using a bucket-brigade algorithm minimizing bounded total variance; we fix its hyperparameter $L=1$ to disable the state-informed mode, thus ensuring a fair comparison (though the availability of variance information seems to be superseded by more informative measurement groups~\cite{Gresch2025}).

Among classical shadow techniques, \acf{RP} (i.e., local-Clifford classical shadows)~\cite{Huang20} uniformly samples random single-qubit bases. 
\acf{DeRP}~\cite{HuangKuengPreskill21} optimizes this process by greedily selecting local bases qubit-by-qubit to minimize a provable energy deviation bound. We used the coefficient-weighted \acs{DeRP} protocol described in Appendix C of the Supplemental Material to Ref.~\cite{HuangKuengPreskill21}, with optional measurement quotas following the authors’ public implementation~\cite{huang_shadows_repo}. 
For comparisons of measurement group pools, we retained all observables in the cost function throughout; for empirical energy estimation, we removed each observable from the cost function once it reached its target measurement count, which substantially reduced the \ac{RMSE} at small shot budgets. 
Finally, \acf{AP}~\cite{Hadfield21} operates identically to \acs{DeRP} but incorporates a randomized, rather than deterministic, qubit coverage order.

\SGAppendixSubsection{Hamiltonian benchmark sets}{subsec:hamiltonian_benchmark_sets}
For \cref{fig:steady_state,fig:pool_and_optimization}, we use the standard five-molecule benchmark set~\cite{adaptiveshadow_repo}. 
In the minimal STO-3G basis, the Hamiltonians for $\mathrm{LiH}$, $\mathrm{BeH}_2$, $\mathrm{H}_2\mathrm{O}$, and $\mathrm{NH}_3$ comprise 630, 665, 1085, and 3056 Pauli strings on 12, 14, 14, and 16 qubits, respectively. 
For $\mathrm{H}_2$, we use the 6-31G basis, which yields 184 Pauli strings on 8 qubits; the STO-3G Hamiltonian contains only 14 Pauli strings on 4 qubits. 
We use the Jordan--Wigner transformation to map the fermionic Hamiltonians to qubits and obtain the exact ground state of each Hamiltonian by diagonalization in the full qubit Hilbert space. 
All numerical simulations herein considered take the exact ground state as the reference state. 
Where the main text shows only the $\mathrm{NH}_3$ results, the corresponding results for the other four molecules are provided in Appendix~\ref{subsec:app_benchmark_replication}. 
The qualitative trends are consistent across all five molecules.

For \cref{fig:extended_benchmark}, we extended the benchmark set by adding $\mathrm{HCl}$, $\mathrm{C}_2$, $\mathrm{HCN}$, $\mathrm{CH}_2\mathrm{O}$, $\mathrm{C}_2\mathrm{H}_4$, and $\mathrm{CO}_2$, all in the STO-3G basis, yielding Hamiltonians on 20, 20, 22, 24, 28, and 30 qubits, respectively. 
We take the geometries of $\mathrm{C}_2$, $\mathrm{C}_2\mathrm{H}_4$, and $\mathrm{CO}_2$ from the PennyLane quantum chemistry dataset~\cite{pennylane_qchem_dataset} and the experimental geometries of $\mathrm{HCl}$, $\mathrm{HCN}$, and $\mathrm{CH}_2\mathrm{O}$ from the NIST Computational Chemistry Comparison and Benchmark Database~\cite{cccbdb_website}, because those found in the PennyLane quantum chemistry dataset~\cite{pennylane_qchem_dataset} did not correspond to the equilibrium configurations. 
For each added molecule, we perform a restricted Hartree--Fock calculation in PySCF~\cite{pyscf_repo} and compute the one- and two-electron integrals in the resulting molecular orbital basis. 
We use these integrals both to construct the fermionic Hamiltonian, which we map to Pauli strings with OpenFermion's Jordan--Wigner transformation~\cite{openfermion_repo}, and to obtain the ground state with PySCF's full configuration interaction solver in the spin-singlet sector at fixed spin-up and spin-down electron numbers. 
Before generating the measurement groups for the extended benchmarks, we sort the nonidentity Pauli terms by increasing absolute coefficient and discard the longest initial segment for which the sum of absolute coefficients does not exceed $1$ mHa. 
We keep the ground state of the original, unpruned Hamiltonian as the reference.

\SGAppendixSubsection{Numerical simulations}{subsec:numerical_simulations}
The runtimes of ShadowGrouping 1.0 and 1.1 presented in \cref{fig:steady_state}(b) were estimated using a laptop with the following hardware specifications: Processor (CPU): Intel Core Ultra 5 125U (12 Cores, 14 Threads); Memory (RAM): 32 GB LPDDR5x @ 6400 MT/s (8-Channel, 128-bit).
However, the corresponding runtimes for the extended benchmark set presented in Fig. \ref{fig:runtime_comparison} were estimated using another laptop with the following hardware specifications: Processor (CPU): Intel Core i7-8550U (4 Cores, 8 Threads); Memory (RAM): 16 GB LPDDR3 @ 2133 MT/s (Dual-Channel).
The numerical simulations involving sampling (as in Figs.~\labelcref{fig:steady_state}(c) and~\labelcref{fig:pool_and_optimization}(b)) were all repeated $100$ times to generate statistics for the estimation of the empirical \ac{RMSE}, which was computed via bootstrapping with 10,000 samples and a confidence interval of 67\%. 
For the extended benchmarks presented in \cref{fig:extended_benchmark}, we fitted the logarithm of the number of shots required by ShadowGrouping to reach chemical precision by ordinary least squares, using qubit count and log Pauli-string count as predictors in separate regressions, with shaded pointwise 95\% confidence bands (see Appendix~\ref{subsec:supp_regression}). 
The code used to generate all results herein presented can be found in the V1\_1 branch of the ``ShadowGrouping'' GitLab repository~\cite{shadowgrouping_repo}.

\SGAppendixSubsection{Regression and extrapolation analysis across extended benchmark set}{subsec:supp_regression}

We analyzed the scaling of the number of shots $N$ required by ShadowGrouping 1.1 to reach an exact RMSE of $1.6$ mHa. We fitted the logarithm of the verified passing shot budget by unweighted ordinary least squares, with one observation per molecule. We used the exponential model 
\begin{equation}
    N(n)=A_n e^{b_n n}
\end{equation}
for the qubit count $n$ and the power-law model 
\begin{equation}
    N(M)=A_M M^{b_M}
\end{equation}
for the number $M$ of nonidentity Pauli terms retained after Hamiltonian truncation. The qubit-count fit used the STO-3G benchmarks with $n\geq 20$, while the Pauli-term-count fit used all available STO-3G benchmarks with verified passing budgets.

We exponentiated the fitted log-shot budget to estimate the conditional median and extended the fitted curves beyond the largest training size to obtain extrapolations. The shaded regions show pointwise 95\% confidence intervals for the fitted median.

\SGAppendixSubsection{Replication of numerical results from main text across benchmark set}{subsec:app_benchmark_replication}

\begin{figure}[htbp]
    \centering
    \includegraphics[width=0.49\textwidth]{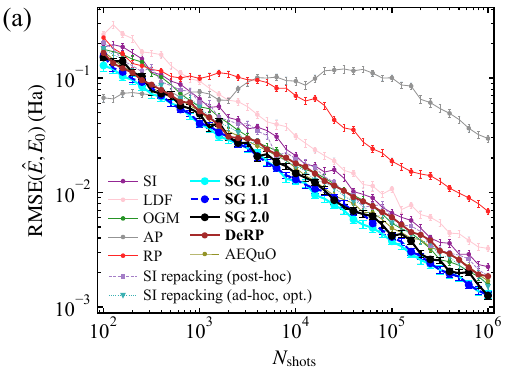}%
    \hfill
    \includegraphics[width=0.49\textwidth]{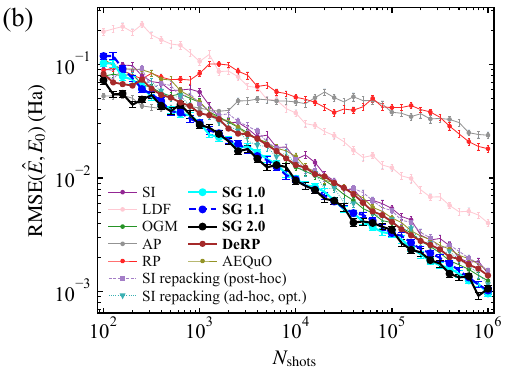}

    \vspace{0.5em}

    \includegraphics[width=0.49\textwidth]{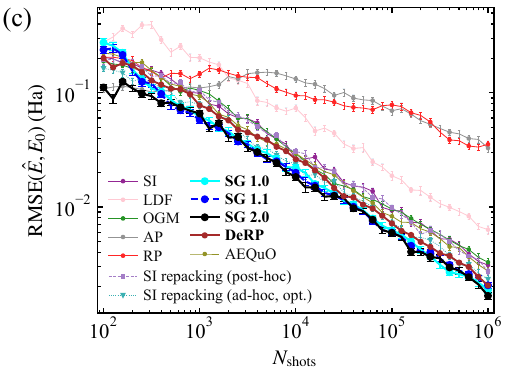}%
    \hfill
    \includegraphics[width=0.49\textwidth]{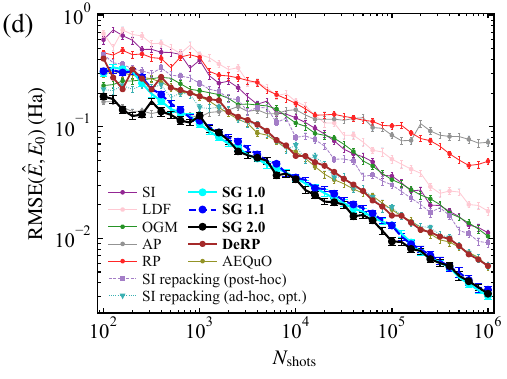}
    \caption{
    Comparison of iterative shot allocation and global optimization under qubit-wise commutativity for four additional molecular Hamiltonians in the standard benchmark set: (a) $\mathrm{H}_2$, (b) $\mathrm{LiH}$, (c) $\mathrm{BeH}_2$, and (d) $\mathrm{H}_2\mathrm{O}$. The \acf{RMSE} as a function of the shot budget demonstrates that all three ShadowGrouping variants (1.0, 1.1, and 2.0) converge to nearly identical performance at large shot budgets, exhibiting the fastest reduction in statistical error among all evaluated protocols. In the low-shot regime (fewer than 1,000 shots), version 2.0 further improves precision through global optimization combined with Pauli-string truncation, exploiting a bias–variance trade-off similar to that employed by the \acf{AP}~\cite{Hadfield21} protocol. This figure extends the results presented in Fig.~\ref{fig:pool_and_optimization}(b) of the main text.}
    \label{fig:app_optimization_comparison}
\end{figure}

This subsection provides the numerical simulation results for the four remaining molecular Hamiltonians ($\mathrm{H}_2$, $\mathrm{LiH}$, $\mathrm{BeH}_2$, and  $\mathrm{H}_2\mathrm{O}$) in the standard benchmark set. \Cref{fig:app_steady_state_benchmark,fig:app_pool_benchmark,fig:app_optimization_comparison} expand upon the results for steady-state convergence (Fig.~\ref{fig:steady_state}(c) in main text), pool quality (Fig.~\ref{fig:pool_and_optimization}(a) in main text), and global optimization (Fig.~\ref{fig:pool_and_optimization}(b) in main text), respectively. In addition, \cref{fig:pool_sizes} shows the size of the measurement group pools of ShadowGrouping 1.1 and Derandomized Shadows~\cite{HuangKuengPreskill21} and how it compares to the number of Pauli strings in the Hamiltonian decomposition and the total number of single-qubit measurement bases.

\begin{figure}[htbp]
    \centering
    \includegraphics[width=0.245\textwidth]{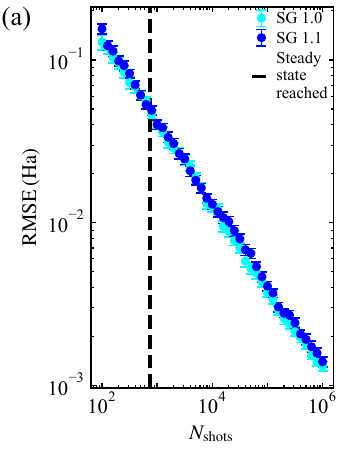}%
    \hfill
    \includegraphics[width=0.245\textwidth]{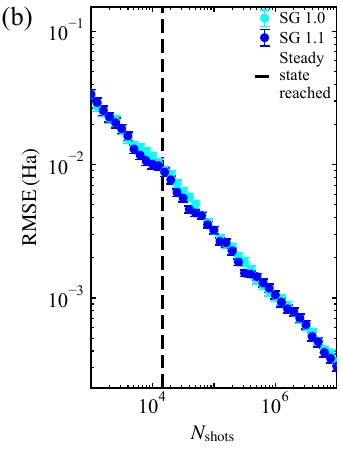}%
    \hfill
    \includegraphics[width=0.245\textwidth]{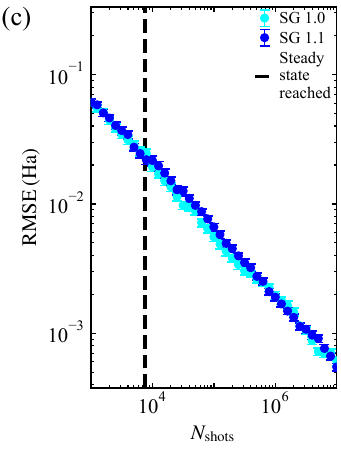}%
    \hfill
    \includegraphics[width=0.245\textwidth]{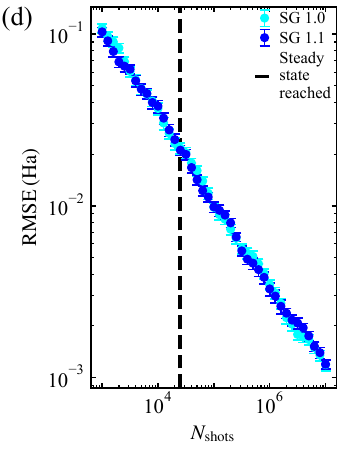}
    \caption{\Acf{RMSE} of the energy estimation as a function of the shot budget for four additional molecular Hamiltonians in the standard benchmark set: 
    (a) $\mathrm{H}_2$, (b) $\mathrm{LiH}$, (c) $\mathrm{BeH}_2$, and (d) $\mathrm{H}_2\mathrm{O}$. 
    The dashed vertical line marks the onset of the steady-state regime for version 1.1. Its precision is indistinguishable from that of the explicit shot-by-shot group generation in version 1.0. This figure extends the results presented in Fig.~\ref{fig:steady_state}(c) of the main text.}
    \label{fig:app_steady_state_benchmark}
\end{figure}

\begin{figure}[htbp]
    \centering
    \includegraphics[width=0.49\textwidth]{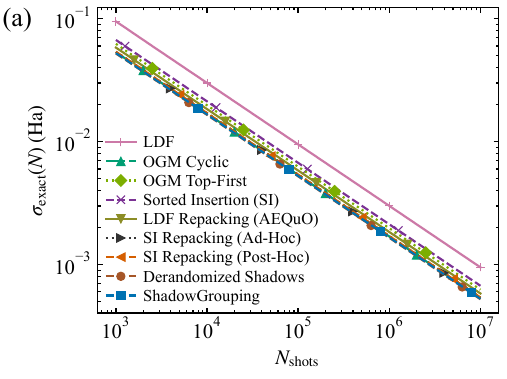}%
    \hfill
    \includegraphics[width=0.49\textwidth]{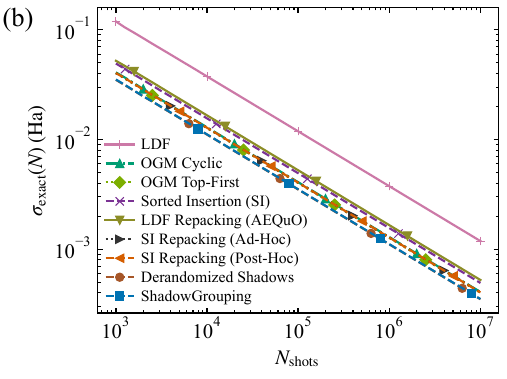}

    \vspace{0.5em}

    \includegraphics[width=0.49\textwidth]{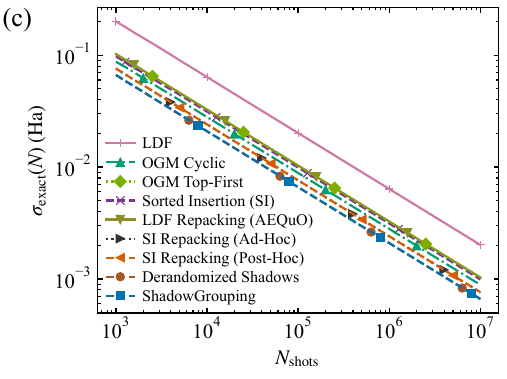}%
    \hfill
    \includegraphics[width=0.49\textwidth]{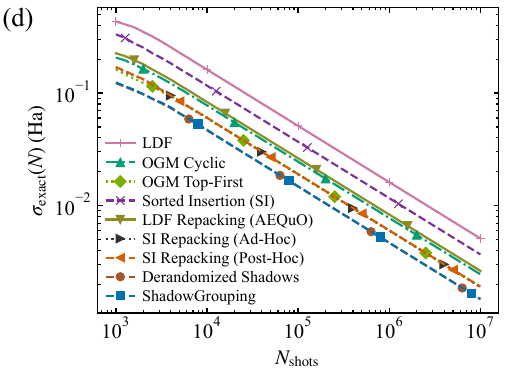}
    \caption{
    Evaluation of measurement-group pools under optimized shot allocation based on the exact RMSE~\eqref{eq:stdev_exact} of the main text as a function of the shot budget for four additional molecular Hamiltonians in the standard benchmark set: (a) $\mathrm{H}_2$, (b) $\mathrm{LiH}$, (c) $\mathrm{BeH}_2$, and (d) $\mathrm{H}_2\mathrm{O}$. Under equivalent global shot-allocation optimization, the adaptively generated ShadowGrouping and Derandomized Shadows~\cite{HuangKuengPreskill21} pools exhibit the fastest reduction in statistical error across all four molecular systems. This figure extends the results in Fig.~\ref{fig:pool_and_optimization}(a) of the main text.}
    \label{fig:app_pool_benchmark}
\end{figure}

\begin{figure}[htbp]
    \centering
    \includegraphics[width=0.8\textwidth]{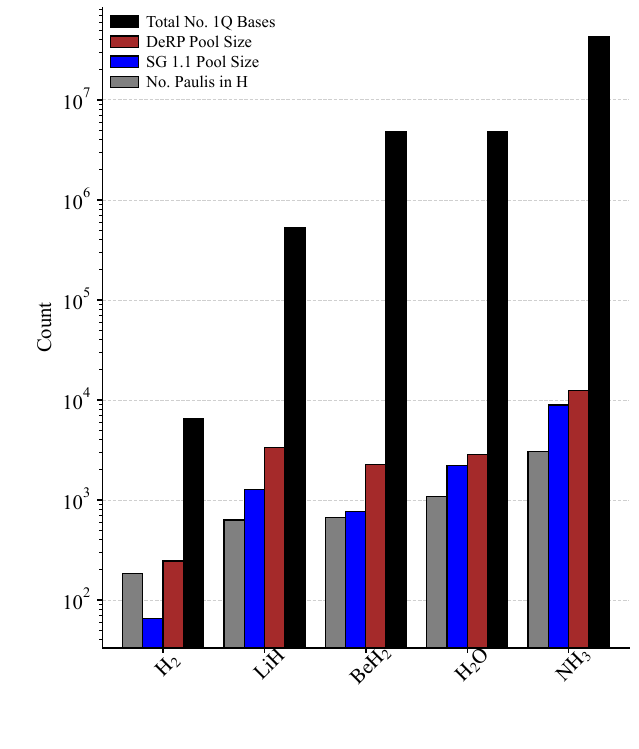}
    \caption{Size of pools of measurement groups adaptively generated by ShadowGrouping 1.1 and Derandomized Shadows~\cite{HuangKuengPreskill21} (upon completing as many shots as ShadowGrouping 1.1 takes to reach the steady-state regime and without removing any Pauli strings from the cost function) for the five molecules in the standard benchmark set. The pool sizes are just a few times the number of Pauli strings in the Hamiltonian decomposition (as also observed in Refs.~\cite{Zhang2023,Kvantify26}), which scales polynomially with the number of qubits $n$. Though larger than the ones generated by static protocols, these adaptive pools still encompass only a small fraction of the exponentially large set of single-qubit measurement bases, which is of cardinality $3^n$ (as each qubit can be measured in the X, Y or Z basis).}
    \label{fig:pool_sizes}
\end{figure}


\clearpage
\restoregeometry
\twocolumngrid

\bibliographystyle{./myapsrev4-2} 
\bibliography{fa_hidden_links,biblio_hidden_links}

\end{document}